\documentclass[5p,times]{elsarticle}

\usepackage[T1]{fontenc}
\usepackage[utf8]{inputenc}
\usepackage{amsmath,amssymb,amsfonts}
\usepackage{graphicx}
\usepackage{textcomp}
\usepackage{booktabs}
\usepackage{array}
\usepackage{multirow}
\usepackage{subcaption}
\usepackage{xcolor}
\usepackage{url}
\usepackage[breaklinks=true,colorlinks=true,linkcolor=black,citecolor=black,%
            urlcolor=black,filecolor=black]{hyperref}
\usepackage{orcidlink}

\hypersetup{pdftitle={Runtime and Power Prediction for OpenFOAM on New AMD EPYC Processors with Gaussian Process Surrogates},pdfauthor={Marcin Lawenda, Łukasz Szustak}}

\graphicspath{{figures/}}

\journal{Future Generation Computer Systems}

\begin{document}

\begin{frontmatter}

\title{Runtime and Power Prediction for OpenFOAM on New AMD EPYC Processors with Gaussian Process Surrogates}

\author[psnc]{Marcin Lawenda\,\orcidlink{0000-0003-4844-3655}\corref{cor1}}
\ead{lawenda@man.poznan.pl}
\author[pcz]{Łukasz Szustak\,\orcidlink{0000-0001-7429-6981}}
\ead{lukasz.szustak@pcz.pl}
\cortext[cor1]{Corresponding author.}

\affiliation[psnc]{organization={Poznan Supercomputing and Networking Center},
            addressline={Jana Pawła II 10},
            postcode={61-139},
            city={Poznań},
            country={Poland}}
\affiliation[pcz]{organization={Czestochowa University of Technology},
            addressline={Dąbrowskiego 69},
            postcode={42-201},
            city={Częstochowa},
            country={Poland}}

\begin{abstract}
Choosing the node count and the placement of message passing interface (MPI) ranks per core complex for a memory-bound computational fluid dynamics (CFD) code on AMD EPYC clusters still relies on benchmarking. This paper presents a Gaussian process surrogate that predicts the elapsed runtime and the socket power of the OpenFOAM motorBike case on five Zen~4 and Zen~5 EPYC systems as configured by the provider. Within the measured processors it predicts runtime with a median error of 5.5\% and power with 0.4\%, against 6.6\% and 0.6\% for tuned gradient boosted trees. For an unmeasured mesh size its runtime error is 6.5\%, against 18\% for the trees. Its 95\% intervals cover 95\% of observations on average. With a noise level per mesh they cover 93 to 97\% on every mesh. A choice counts as optimal when it lies within the measured run-to-run noise of the best configuration. On fully measured processors the surrogate reaches this in 32 to 38 of 40 decisions, no better than reusing the optimum of the nearest measured mesh. With a random quarter of a processor measured, its choices reach about 95\% of the optimum, against 82 to 84\% for the best measured run. An unmeasured processor has a runtime RMSE of 28 to 80\%, but a distance signal flags four of the five. After twenty runs of a new processor the choices reach 95\% of the runtime optimum, against 78\% for the best run. The surrogate is needed where measurements are missing.
\end{abstract}


\end{frontmatter}

\section{Introduction}
\label{sec:introduction}

Computational fluid dynamics (CFD) is one of the most demanding classes of workloads on high performance computing (HPC) clusters. Its cost has two linked components, the elapsed time of a job and its energy. Scheduling decisions are made within fixed power and budget limits. Predicting how a CFD case will behave on a given cluster configuration before it is launched has therefore become an operational question.

Within a few years AMD EPYC processors have gone through several microarchitecture generations: Genoa (Zen 4), Genoa-X (Zen 4 with 3D V-Cache), Turin (Zen 5) and Turin-c (Zen 5c, a dense variant built for cloud workloads). Each changes the core count, the cache hierarchy or the memory bandwidth per socket. For a memory-bound application such as OpenFOAM these changes are not incremental. The node count and the placement of message passing interface (MPI) ranks per core complex (CCX) that work best on one generation often do not carry over to the next.

In practice an efficient configuration is still found by benchmarking every new architecture. The benchmark varies the number of nodes and the MPI placement while measuring runtime and power. Collecting the runs of this study took several months, because each architecture became available at a different time and every run had to be repeated after a change of the platform or its software. The solver itself used only about 100 node hours. The cost lay mainly in access to each platform and in preparing a mesh and a decomposition for every placement. The measurements do not transfer to the next generation and give no basis for deciding how many further runs would improve the choice.

A model that predicts runtime and power before a job starts could be placed in the resource manager of the cluster. A user submits a case with its mesh and states what matters for that job. The scheduler evaluates the model for every node count and placement the machine allows and allocates the best match. The request typically takes one of three forms: the shortest time to solution, the lowest cost in energy or node hours, or a balanced choice that uses markedly fewer resources for a small increase in runtime. For such a scheduler to act on a prediction it must also know how reliable the prediction is and when the model is asked about hardware it has not measured. These three requirements, an accurate prediction, an error band that holds its nominal level and a signal for unfamiliar hardware, define the scope of this work.

\subsection{Motivation and Contributions}
This work builds on an analytical model of the trade-off between performance and energy for the Milan generation \cite{law2025prediction} and on a profiling study across architectures from Rome to Bergamo \cite{law2025evaluating}. Both characterise an architecture after it has been measured. Neither predicts how a new configuration will behave, covers Zen~5 or quantifies the uncertainty of its predictions. This paper trains one surrogate jointly across five processors that predicts the elapsed runtime and the aggregate socket power from hardware and configuration features. Its contributions are the following.

\begin{itemize}
\item A Gaussian process (GP) on logarithmic features predicts the elapsed runtime with a median error of 5.5\% and the power with 0.4\%. It is more accurate than tuned gradient boosted trees on power and for unmeasured mesh sizes (Sections~\ref{sec:surrogate-modelling} and \ref{sec:surrogate-accuracy}).
\item The choices of node count and placement are scored against the measured run-to-run noise of the elapsed time. On fully measured processors a model adds little to reusing the optimum of the nearest measured mesh. With a random quarter of a processor measured it adds more than ten points of runtime efficiency over the best measured run and the lookup (Section~\ref{sec:performance-energy}).
\item A planned partial sweep of two interior meshes costs 13\% of the node hours of a full sweep and with the nearest-mesh lookup already yields choices within about 2\% of the optimum (Section~\ref{sec:sparse-grid}).
\item The error on a processor that was never measured and the number of runs needed to onboard it are quantified. A distance signal flags four of the five withheld processors (Section~\ref{sec:generalization}).
\item The native intervals of the GP are compared with conformal intervals per confidence level, per mesh and under a change of processor (Section~\ref{sec:uncertainty-al}).
\end{itemize}

The surrogate is an interpolator within the measured processors, since five processors are too few to fix the effect of the hardware on runtime. The experiments that define this scope are reported in full, including the cases in which the surrogate is inaccurate or no better than a simple rule. Section~\ref{sec:related-work} reviews related work and Section~\ref{sec:methodology} describes the platforms, the measurements and the models. Section~\ref{sec:experiments-methodology} gives the protocols. Sections~\ref{sec:performance-energy} to \ref{sec:chain-explainability} report the results, Section~\ref{sec:discussion} discusses the limits and Section~\ref{sec:conclusion} concludes.

\section{Related Work}
\label{sec:related-work}

\subsection{Prior Work}
This paper builds on two studies from the same measurement campaign. The first is an analytical model of the trade-off between performance and energy for the Milan generation that introduced the CVOPTS metric \cite{law2025prediction}. The second is an empirical study across architectures from Rome to Bergamo, using AMD~\textmu{}Prof and LIKWID profiling, that introduced the FVOPS metric \cite{law2025evaluating}. Both belong to a longer line of work in which profiling was used to remove bottlenecks in HPC codes \cite{szu2023pyprofiling}. In all of them the profiling explains an architecture after it has been measured.

The closest prior work is our conference paper \cite{law2026ppam}, which uses the same 560 measured configurations. It measures the trade-off between speed and node hours, explains it with the L3 miss rate and the halo traffic and recommends a configuration for a new mesh from the nearest measured mesh. Gradient boosted trees serve there only as a reference predictor, without intervals and without transfer to other processors. The present paper adds the GP surrogate of runtime and power and evaluates its decisions for unmeasured meshes and for sparsely measured or unseen processors. It also adds prediction intervals, active learning, the onboarding of a new processor and the attribution of the predictions to the features. It replaces the CPU time of the earlier studies by the elapsed time of the solver run and scores the decisions against the measured noise of that time. It confirms that the nearest-mesh rule of \cite{law2026ppam} is hard to beat on a fully measured processor.

\subsection{Machine Learning Surrogates for HPC Performance and Energy}
Analytical performance models explain throughput from a few hardware bounds. The Roofline model relates attainable performance to arithmetic intensity and peak memory bandwidth \cite{williams2009roofline} and its descendants calibrate one ceiling per level of the memory hierarchy \cite{marques2020adcarm}. Tools in the Extra-P family fit scaling functions to measured runs with fewer measurements \cite{ritter2020sampling} and with robustness to noise \cite{ritter2021noise}. These models are interpretable and extrapolate by construction, but they describe one bottleneck or one scaling axis at a time.

Learned models map a configuration to its performance directly \cite{flores2021slr}. Regression and neural network models trained on a sample of simulated configurations predict a whole design space \cite{ipek2006efficiently,lee2006accurate}. Program similarity predicts the performance of an application from similar benchmarks \cite{hoste2006performance}. Benchmarks on scientific applications find tree ensembles and boosting among the most accurate learners \cite{malakar2018benchmarking,sun2020automated}. Here gradient boosting \cite{chen2016xgboost} serves as the reference model and the surrogate is a GP regression \cite{rasmussen2006gp}, which provides its own predictive uncertainty. Hybrid models add an analytical model so that predictions extend to larger problems \cite{chennupati2021ppt}. Production studies describe how runtime prediction is integrated into operational workflows \cite{menear2023runtime}. Learned models are only as broad as their training data. This has been addressed by transfer across scales \cite{marathe2017transfer} and platforms \cite{valov2017transferring} and by hardware specifications as features for an unseen architecture \cite{yokelson2023newarch}. Most studies report point predictions without a calibrated statement of their uncertainty.

Energy efficiency in HPC has its own literature \cite{czarnul2019survey}. Job power has been predicted from submission data \cite{borghesi2016predictive,saillant2020rjms}. MuMMI compares ten learners for joint performance and power prediction \cite{wu2023mummi}. A job power dataset at production scale is available \cite{antici2023pm100} and job power profiles have been classified from the job script \cite{menear2025power}. Performance has also been traded against energy under a power cap at run time \cite{krzywaniak2022depo}. The present paper predicts the socket power jointly with runtime and uses both to choose a configuration.

\subsection{Active Learning and Uncertainty Quantification}
When each training point costs a benchmark run, the choice of the next run is a modelling decision. Uncertainty sampling queries where the model is least confident and query by committee where an ensemble disagrees most \cite{tharwat2023survey}. For regression, greedy space filling designs are competitive with both \cite{wu2019greedy}. Bayesian optimisation \cite{shahriari2016bo} places a GP over the objective and dominates when the goal is an optimum. In HPC these ideas have built performance models from few runs \cite{balaprakash2013active,duplyakin2016active} and tuned applications in GPTune \cite{liu2021gptune}, Bliss \cite{roy2021bliss} and ytopt \cite{wu2025ytopt}.

A prediction that drives a scheduling decision needs an estimate of its error. The literature separates aleatoric uncertainty, the scatter of the measurement, from epistemic uncertainty, the lack of knowledge of the model \cite{hullermeier2021uncertainty}. The spread of a tree ensemble measures how much the members disagree, not how far the truth lies from their mean. Conformal prediction \cite{vovk2022algorithmic,angelopoulos2023gentle} guarantees nominal coverage when calibration and test points are exchangeable. Its split variant needs one fit and a calibration set \cite{lei2018distributionfree}, normalised variants scale the interval by a local difficulty \cite{johansson2021normalized} and Mondrian variants calibrate each group separately \cite{vovk2022algorithmic}. The guarantee is lost under distribution shift \cite{tibshirani2019covariate,barber2023beyond}. A query about an unmeasured processor is such a shift, so the paper measures the coverage under it (Section~\ref{sec:uq-shift}).

\section{Materials and Methods}
\label{sec:methodology}

\subsection{Hardware Platforms}

The study covers five AMD EPYC processor models of two generations, in nodes with two sockets of the same model. Four nodes each are available with Genoa, Genoa-X and Turin with 96 cores (Turin-96), two nodes with Turin with 128 cores (Turin-128) and four nodes with Turin Dense with 192 cores, called Turin-c below. The Genoa-X platform and the 96-core Turin platform use ConnectX-6 InfiniBand adapters at 200 Gb/s. The Genoa, 128-core Turin and Turin-c platforms use ConnectX-7 adapters at 400 Gb/s. All platforms run Rocky Linux 9 and were accessed remotely on infrastructure provided by AMD. AMD configured the firmware settings, including power limits, determinism mode and boost policy, as well as the frequency governor, memory population, MPI transport layer and file system. The observed socket power (Table~\ref{tab:AMDCPUs}) shows that the sockets run close to a fixed ceiling. The Genoa sockets draw about 400~W against a nominal thermal design power (TDP) of 360~W, which indicates a power limit raised by the provider.

\begin{table}[!ht]
\caption{Specification of a single processor and observed socket power}
\label{tab:AMDCPUs}
\setlength{\tabcolsep}{3pt}
\resizebox{\columnwidth}{!}{%
\begin{tabular}{lccccc}
\toprule
CPU Type	&	9654	&	9684X	&	9655	&	9755	&	9965	\\
\midrule
Codename	&	Genoa	&	Genoa-X	&	Turin	&	Turin	&	Turin	\\
Architecture	&	Zen 4	&	Zen 4	&	Zen 5	&	Zen 5	&	Zen 5c	\\
Cores	&	96	&	96	&	96	&	128	&	192	\\
Clock [GHz] & 2.4 & 2.55 & 2.6 & 2.7 & 2.25 \\
All-core boost [GHz] & 3.55 & 3.42 & 4.1 & 4.1 & 3.35 \\
L1i/L1d [KB]	&	32/32	&	32/32	&	32/48	&	32/48	&	32/48	\\
L2 per core [MB]	&	1	&	1	&	1	&	1	&	1	\\
CCX	&	8-core	&	8-core	&	8-core	&	8-core	&	16-core	\\
L3 CCD [MB]	&	32	&	96	&	32	&	32	&	32	\\
\#CCD in CPU	&	12	&	12	&	12	&	16	&	12	\\
Total L3 [MB]	&	384	&	1152	&	384	&	512	&	384	\\
L3 per core [MB]	&	4	&	12	&	4	&	4	&	2	\\
Memory channels	&	12	&	12	&	12	&	12	&	12	\\
Set memory rate [MT/s] & 4800  & 4800 & 6000 & 5600 & 6400 \\
Max. memory rate [MT/s] & 4800  & 4800 & 6400 & 6400 & 6400 \\
TDP [W] & 360 & 400 & 400 & 500 & 500 \\
Median socket power [W] & 399 & 401 & 387 & 485 & 484 \\
Max. socket power [W] & 407 & 409 & 399 & 495 & 496 \\
\bottomrule
\end{tabular}}
\end{table}

\begin{figure*}[!ht]
\centering
\includegraphics[width=0.75\linewidth]{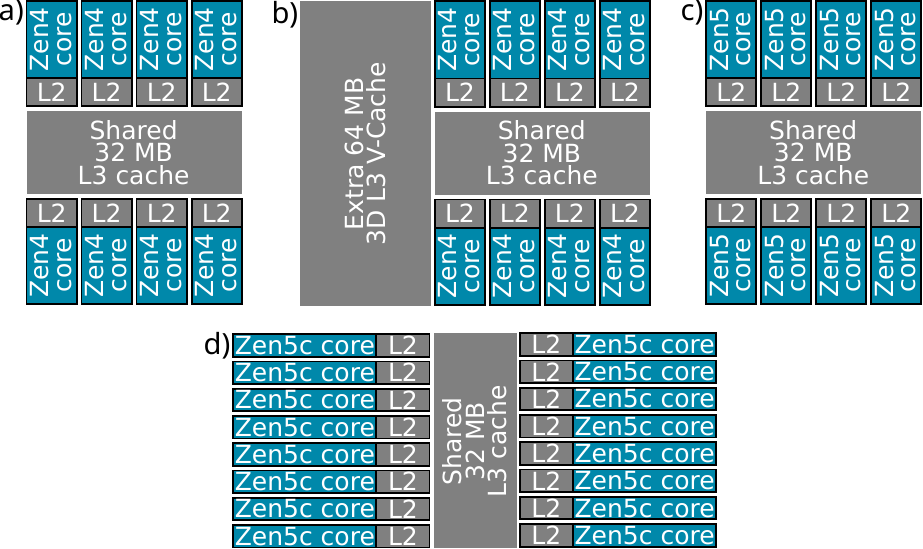}
\caption{Layout of the CCD and CCX with shared L3 cache: a) Genoa, b) Genoa-X, c) Turin and d) Turin-c.}
\label{fig:AMDCCX}
\end{figure*}

Every socket has 12 DDR5 memory channels and is configured as four non-uniform memory access (NUMA) domains (NPS4). The EPYC 9654 (Genoa) integrates 96 cores in 12 core complex dies (CCDs), each holding one CCX of 8 cores that shares 32~MB of L3 cache, with DDR5-4800 memory. The EPYC 9684X (Genoa-X) stacks 64~MB of 3D V-Cache on every CCD, which triples the L3 capacity to about 12~MB per core. The EPYC 9655 (96 cores, 12 CCDs) and EPYC 9755 (128 cores, 16 CCDs) keep the CCX of 8 cores, enlarge the L1 data cache to 48~KB and run their memory at 6000 and 5600~MT/s. The EPYC 9965 (Turin-c) packs 192 cores into 12 CCDs, each a single CCX of 16 cores that shares 32~MB of L3 cache, so the L3 capacity per core falls to 2~MB. Figure~\ref{fig:AMDCCX} shows the CCX organisation of the four designs.

\subsection{Benchmark Application}

The motorBike case is a tutorial of the OpenFOAM distribution that simulates the turbulent flow around a motorbike with a rider in a wind tunnel. It uses the unstructured mesh generator snappyHexMesh and the simpleFoam solver for the steady Reynolds-averaged Navier–Stokes (RANS) equations of an incompressible fluid. It is frequently used to evaluate OpenFOAM performance \cite{galeazzo2024cfd} and resembles the urban air pollution solver of \cite{law2025prediction}. The case setup follows \cite{law2025evaluating}, with a domain of $20 \times 8 \times 8$~m and an inlet velocity of 20~m/s. The motorbike is a no-slip wall, the ground a wall moving at the inlet velocity and the sides and top are slip walls. Eight meshes from 168k to 39.4M cells are generated for the same geometry (Table~\ref{tab:motorMeshes}).

\begin{table}[!ht]
\caption{Meshes of the motorBike case}
\label{tab:motorMeshes}
\begin{center}
\setlength{\tabcolsep}{4pt}
\begin{tabular}{lrrrr}
\toprule
 & & \multicolumn{3}{c}{Cells per core on one node} \\
\cmidrule(lr){3-5}
Name & Cells & 2$\times$96 & 2$\times$128 & 2$\times$192 \\
\midrule
xsmall & 167555  & 873   & 655    & 436   \\
small  & 355474  & 1851  & 1389   & 926   \\
smid   & 603547  & 3143  & 2358   & 1572  \\
mid    & 1897187 & 9881  & 7411   & 4941  \\
high   & 4166441 & 21700 & 16275  & 10850 \\
mhigh  & 6657491 & 34674 & 26006  & 17337 \\
uhigh  & 11900363 & 61981 & 46486 & 30991 \\
xhigh  & 39400357 & 205210 & 153908 & 102605 \\
\bottomrule
\end{tabular}
\end{center}
\end{table}

The solver settings follow the tutorial of OpenFOAM v2112. The SIMPLEC algorithm solves the RANS equations with the $k$-$\omega$ SST turbulence model, geometric agglomerated algebraic multigrid for the pressure and a smoothed Gauss–Seidel solver for the other fields. Every run performs 200 iterations and writes the fields once, at the last iteration. Scotch decomposes the mesh into one subdomain per MPI rank. Depending on the placement, the rank count ranges from one half to one and a half times the number of physical cores on the processors with 8-core CCXs and from one quarter to one and a quarter on Turin-c. Ranks are bound to cores with an Open MPI rankfile, so that each placement assigns a fixed number of ranks to every CCX. Simultaneous multithreading is enabled, so the placements with more ranks than cores run the additional ranks on second hardware threads. Because Scotch assigns subdomains of equal size, the ranks that share a core run slower and the others wait for them. These placements are included to study the code when hardware threads are used. OpenFOAM is compiled with AOCC 5.0 \cite{AOCC} with \texttt{-O3} and \texttt{-march=znver4} or \texttt{znver5} and linked against Open MPI 4.1.5 on all platforms.

\subsection{Runtime Measurement and Measurement Noise}
\label{sec:runtime-def}

The runtime in this paper is the elapsed wall clock time of the solver run. The run script records the time before and after the MPI launch of simpleFoam. The value thus includes the start of the MPI processes, the reading of the mesh, all 200 iterations and the final write. It is the time a user waits for and pays for in node hours. The earlier studies \cite{law2025prediction,law2025evaluating} used the CPU time that OpenFOAM reports after each iteration, taken over the last 199 iterations. That quantity is a median of 0.65 of the elapsed time over the corpus. It omits the start-up and the first iteration. These take a median of 4~s on the smaller meshes and 11~s on the largest, with large scatter. They make up 44\% of the elapsed time on the smallest mesh and 4\% on the largest. The CPU time also understates the iterations themselves: on runs of at least 30~s the elapsed time of the 199 iterations exceeds their CPU time by a median of 18\%.

Each configuration was run up to five times: once for the timing, up to twice for the power traces and twice for profiling. The corpus value is the elapsed time of the timing run for 542 configurations. Where that run carries no timestamp, the profiling run (10) or a power run (8) is used. The power runs are avoided because the trace recorder lengthens them. The profiling run gives an estimate of the measurement noise. The time of the 199 iterations varies between runs by a median of 1.4\% and by 14\% at the 90th percentile. The elapsed time varies more, because the start-up varies. The \emph{noise level} of a configuration is the relative difference between the elapsed times of its timing run and its profiling run. It has a median of 3 to 6\% per mesh and a 90th percentile of 13 to 31\% on the seven larger meshes. On the smallest mesh, whose runs last only a few seconds, the 90th percentile reaches 48\%. These noise levels are used to score the decisions (Section~\ref{sec:experiments-methodology}).

\subsection{CVOPTS, Power and Profiling}
\label{sec:cfd-workload}

For continuity with the earlier work, efficiency is also expressed by the CVOPTS metric \cite{law2025prediction}, the average number of cells per rank divided by the time of one iteration. A higher value means a higher throughput per MPI rank. The package power of each socket was recorded with the AMD $\mu$Prof command line interface \cite{uProf51} once per second in a separate power run. This power excludes memory modules, network adapters, fans and power supply losses. The average power is the mean of all samples during the solver run, summed over the sockets of all nodes. Energy is this power multiplied by the elapsed runtime. Throughout the paper, power and energy denote this socket package power and its integral. Hardware counters and MPI volumes were recorded in further separate runs with AMDuProfPcm and the $\mu$Prof MPI tracing tool, following \cite{law2025evaluating}. They are not model inputs, because they are unavailable before the run they would predict.

\subsection{Surrogate Modelling}
\label{sec:surrogate-modelling}

\subsubsection{Problem Statement}
\label{sec:problem}
A run is described by a hardware vector $\mathbf{h}$ and a vector $\mathbf{a}=(m, N, r)$ of the mesh size $m$ in cells, the number of nodes $N$ and the number of MPI ranks $r$ placed on each CCX. With $n_{\mathrm{CCX}}$ CCXs and $n_{\mathrm{cores}}$ cores per processor, $r$ fixes the total rank count $R = 2\,N\,n_{\mathrm{CCX}}\,r$, the cells per rank $m/R$ and the share of cores in use, $p = R/(2\,N\,n_{\mathrm{cores}})$. The surrogate consists of two learned functions,
\begin{equation}
  \hat{T} = f_T(\mathbf{h}, \mathbf{a}), \qquad \hat{P} = f_P(\mathbf{h}, \mathbf{a}),
\end{equation}
which predict the elapsed runtime $T$ and the aggregate socket power $P$. A hat denotes a prediction. Energy follows as $\hat{E} = \hat{P}\,\hat{T}$ and the node hours as $N\,\hat{T}$. For a mesh $m$ on a machine $\mathbf{h}$ the recommendation optimises the requested objective over the feasible set $\mathcal{A}(\mathbf{h})$ of node counts and placements. The objectives are the shortest runtime, the lowest energy, the fewest node hours and the highest CVOPTS, $\widehat{\mathrm{CVOPTS}} = (m/R)/(\hat{T}/199)$. The balanced objective takes the fewest node hours among the configurations whose predicted runtime is within 25\% of the fastest,
\begin{equation}
  (N^{\star}, r^{\star}) = \arg\min_{(N,r)\,\in\,\mathcal{A}(\mathbf{h}),\ \hat{T} \le 1.25\,\hat{T}_{\min}} N\,\hat{T}(\mathbf{h}, (m, N, r)).
\end{equation}
All model inputs are known before the run starts, so a recommendation costs one evaluation of $f_T$ and $f_P$ per candidate and no benchmark. The constant 199 in CVOPTS is kept from the earlier studies and does not affect any choice.

\subsubsection{Dataset}
\label{sec:dataset}
The corpus holds 560 configurations: five processors, one, two and four nodes, five placements per processor and the eight meshes of Table~\ref{tab:motorMeshes}. The placements are $r \in \{4,6,8,10,12\}$ on the 8-core CCXs and $r \in \{4,8,12,16,20\}$ on the 16-core CCX of Turin-c. The 128-core Turin was measured on one and two nodes only, so it contributes 80 configurations and the other processors 120 each. The older Rome, Milan, Milan-X and Bergamo parts of the earlier studies \cite{law2025prediction,law2025evaluating} are not used, since the study targets the current generations. The rank count spans 96 to 1920, the load 87 to $4.1\times10^{5}$ cells per rank, the runtime 4.4 to 549~s and the power 0.62 to 3.96~kW. The runs kept for each processor come from one unchanged software and platform state.

\subsubsection{Feature Representation}
\label{sec:feature-representation}
The surrogate works on logarithms, because runtime spans two orders of magnitude and depends on mesh size, rank count and bandwidth close to a power law. The production feature set holds the logarithms of six configuration quantities (mesh cells, node count, ranks per CCX, total ranks, cells per rank and share of cores in use) and of nine hardware quantities of Table~\ref{tab:AMDCPUs} (core count, cores per CCX, L3 per core, memory bandwidth per core, memory transfer rate, L1 data cache, base clock, all-core boost clock and TDP). It holds no processor label, so a processor is described only by its specification. Two extensions were compared (Section~\ref{sec:gen-gap}): a one-hot processor label and nine dimensionless ratios such as the working set per megabyte of L3, the bandwidth per rank and the CCX occupancy.

\subsubsection{Gaussian Process Surrogate}
\label{sec:gp}
Both $f_T$ and $f_P$ are GP regressions \cite{rasmussen2006gp} of the logarithm of the target on the standardised features. The runtime model uses a Mat\'ern kernel with smoothness $5/2$, one length scale per feature and a white noise term. The power model adds a linear kernel, which lets it extrapolate along the hardware descriptors when a processor is withheld (Section~\ref{sec:gen-gap}). The hyperparameters are fitted by maximising the marginal likelihood of the training data of each fold with L-BFGS. A short length scale means that the prediction changes quickly along that feature. On the full corpus the runtime model has its shortest length scales for cells per rank (4.4), the share of cores in use (7.9), node count (8.6) and L3 per core (9.6), followed by memory transfer rate, bandwidth per core and total ranks (13 to 14). It ignores core count, clocks, TDP, cores per CCX and the L1 cache (length scales above $10^{3}$). Power depends mainly on node count and rank count through the linear term. The hardware length scales rest on five processors with collinear descriptors and do not identify causal effects. The point prediction is the median $\exp(\mu)$ of the lognormal predictive distribution. Its standard deviation $\sigma$ on the log scale is a relative uncertainty. It is used for the intervals, the abstention signal and the acquisition rule.

\subsubsection{Gradient Boosted Trees}
\label{sec:xgb}
The reference model is a pair of XGBoost ensembles \cite{chen2016xgboost} (XGB) on the untransformed targets, with the raw hardware columns, the dimensionless ratios and one-hot processor and platform labels as inputs. Each target has its own hyperparameters, found by a 40-iteration random search under 5-fold cross-validation on the full corpus. Tuning lowers the root mean square error (RMSE) by 16\% on runtime and 9\% on power against the untuned configuration of 500 trees of depth 6. The search saw every run, so the tuned trees are slightly favoured. In the tables XGB denotes the tuned model. A second variant (XGB log) is trained on the logarithm of the target with the features of the GP. It remains part of the method because it predicts an unseen processor better than the GP while few runs of that processor exist (Section~\ref{sec:gen-fewshot}). Weighting runs by the rarity of their configuration changes nothing. Removing runs with extreme cross-validated residuals raises the test error. Neither is therefore used.

\subsubsection{Prediction Intervals}
\label{sec:intervals}
The 95\% interval of the GP is $\exp(\mu \pm 1.96\,\sigma)$, which is multiplicative. Conformal alternatives were evaluated against it. Split conformal prediction refits the model on 80\% of the training rows and takes the finite-sample conformal quantile of the absolute log residuals on the remaining 20\% as the half width of a band on the log scale. Normalised split conformal prediction divides each calibration residual by $\sigma$ and scales the interval by $\sigma$. A Mondrian variant calibrates each mesh separately \cite{vovk2022algorithmic}. A last variant keeps the predictive mean of the GP but replaces its single noise term by a noise variance per mesh, estimated from inner cross-validated residuals of the training runs. Several estimators of this variance were compared on the same splits, so its coverage is somewhat optimistic. The surrogate reports the native interval.

\subsubsection{Acquisition Rule}
\label{sec:acquisition}
When new measurements can be made, the surrogate proposes which ones. In each round the \emph{alternate} rule takes the five candidates with the largest runtime $\sigma$ and then the five with the largest power $\sigma$, skipping duplicates. It is compared with random selection, with ranking by the sum of the two values of $\sigma$, with ranking by the mean of their ranks and with greedy space filling \cite{wu2019greedy}.

\subsubsection{Configuration Recommendation}
\label{sec:recommendation}
For a given mesh the surrogate predicts runtime and power for every node count and placement the target machine admits and selects the configuration that is best for the requested objective. Where a configuration has been measured, its measured value replaces the prediction. The GP is smooth in mesh size, so the mesh need not be one of the measured ones as long as it lies within the measured range.

\section{Experimental Protocols}
\label{sec:experiments-methodology}

All errors are measured on runs that the model did not see in training. Within the measured processors, models are compared by 5-fold cross-validation stratified by node count, the \emph{random split}. Ten splits (fold seeds 100 to 109) give the mean and standard deviation. Tables of single predictions use one further split (fold seed 42). All models use the same folds, so the comparisons are paired.

\emph{Leave one mesh out} (LOMO) withholds all runs of one mesh and trains on the other seven, as for a user who brings a new resolution to known hardware. The smallest and largest meshes can only be reached by extrapolation, so errors are also reported for the six interior meshes. \emph{Leave one architecture out} (LOAO) withholds all runs of one processor and trains on the other four. Four of the processors form two pairs of the same generation, so a stricter variant withholds both Zen~4 parts or both 8-core Turin parts together. LOAO errors are reported as RMSE relative to the mean of the withheld target. The five folds are treated as five case studies.

\label{sec:sparse-protocol}
The \emph{sparsely measured processor} protocol treats a fraction $f\in\{0.25, 0.5, 0.75\}$ of the runs of one processor as measured, stratified by mesh and repeated over ten seeds. The other four processors stay in training. Three baselines use only the measured runs of the processor itself: interpolation along each measured curve, the lookup of the nearest measured configuration of the same mesh and the best measured configuration. Four further baselines also use the other processors: the log target trees, the bandwidth rule of Section~\ref{sec:generalization} corrected by the measured runs, the optimum of the nearest processor on the same mesh and the best fixed configuration of the other four processors. Four planned sweeps of about a quarter of the runs are also compared (Section~\ref{sec:sparse-grid}).

\emph{Onboarding} extends LOAO by moving $k$ runs of the withheld processor into the training set, with $k$ from 0 to 20. For each processor, 40\% of its runs are set aside as a test subset, stratified by mesh. The $k$ runs are drawn from the rest. This is repeated for five test subsets. The $k$ runs are taken either by a stratified sweep, one run per mesh in turn over five seeds, or by the largest predictive $\sigma$. The decisions are made over the full grid of the new processor, with the onboarding runs at their measured values.

\emph{Abstention} uses two signals: the Euclidean distance of a query to its nearest training point in the standardised feature space and the predictive $\sigma$ of log runtime. Each is reported as a ratio to its median over the in-distribution test runs. A threshold is set either on all five withheld processors together or, nested, for each processor from the other four only.

\emph{Metrics.} Point predictions are scored by RMSE and by the median absolute percentage error (MdAPE). The RMSE is dominated by the largest runs, so the MdAPE reflects the typical relative error better. Intervals are scored by their coverage at four nominal levels, overall and per mesh, by their width, by the Winkler score and by the continuous ranked probability score (CRPS). With five processors, the exact sign flip test over processors cannot reach $p<0.05$ (its smallest value is 0.0625), so consistency across all five processors is reported. A decision is scored by its \emph{efficiency}, the measured value of the objective at the optimum divided by its measured value at the selected configuration (inverted for CVOPTS). An efficiency of 100\% means that the measured optimum was found. A runtime optimum is only as precise as the runtimes behind it. A choice $j$ is therefore counted as \emph{within noise} of the optimum $i$ when $|T_j - T_i| \le \sqrt{(n_i T_i)^2 + (n_j T_j)^2}$. Here $n$ is the noise level of Section~\ref{sec:runtime-def}, replaced by the median of its processor and mesh where it is missing. The same rule is applied to CVOPTS, energy and node hours. This criterion separates real errors from choices that a repeated measurement could reverse.

The GPs use scikit-learn 1.7.2, the trees XGBoost 3.2.0 and the random forest scikit-learn with 500 trees, under Python 3.12. Features are standardised on the training data of each fold.

\section{Evaluation of the Recommendation}
\label{sec:performance-energy}

\subsection{Choices on the Measured Processors}
\label{sec:peak-check}
The recommendation is tested on every combination of processor and mesh, 40 decisions per objective, each among all measured node counts and placements of that processor. Each prediction comes from a model that did not see that configuration in training. Table~\ref{tab:decisions} gives the mean efficiency over the ten random splits, the LOMO result and the number of choices within noise of the optimum. Three baselines need no model. The lookup applies the measured optimum of the nearest other mesh on the same processor, the rule of \cite{law2026ppam}. The best fixed rule applies the node count and placement that is best on average over all decisions, chosen with hindsight. The uniform random choice shows how hard each decision is.

\begin{table*}[!t]
\caption{Decision efficiency (\%) on the measured processors, mean over ten splits. Brackets: choices within noise of the optimum (of 40, one split) or, for the balanced objective, the share that exceeds the runtime limit}
\label{tab:decisions}
\centering
\begin{tabular}{lccccc}
\toprule
 & CVOPTS & Runtime & Energy & Node hours & Balanced \\
\midrule
GP, random split & 98.6 (38) & 95.9 (38) & 95.4 (32) & 94.4 (32) & 94.2 (12\%) \\
GP, LOMO & 98.5 (37) & 96.7 (37) & 96.5 (36) & 95.4 (33) & --- \\
XGB, random split & 98.6 (38) & 93.3 (30) & 94.9 (30) & 94.4 (26) & 93.2 (17\%) \\
XGB, LOMO & 97.7 & 91.7 & 95.2 & 97.6 & --- \\
Lookup, nearest mesh & 98.1 (36) & 97.3 (37) & 97.1 (37) & 97.8 (36) & 91.6 (8\%) \\
Best fixed rule & 98.8 & 86.9 & 95.0 & 92.9 & --- \\
Uniform random & 37.6 & 62.2 & 58.1 & 59.3 & 67.4 (74\%) \\
\bottomrule
\end{tabular}
\end{table*}

The GP chooses well for every objective, including when the mesh is new to it. Its runtime choices are better than those of the trees on four of the five processors, with a mean lead of 2.7 points. For energy and node hours the two models are close. Counted within noise, 38 of the 40 runtime choices of the GP and 32 of its 40 energy and node hour choices are as good as the measured optimum. The exact optimum is hit in 30, 21 and 21 cases. The lookup is slightly better on average, for runtime on four of the five processors and for energy and node hours on all five. Its choices are within noise in 36 or 37 of 40 cases. A fully measured processor therefore needs no surrogate to choose a configuration for a new mesh. The best fixed rule is competitive only for CVOPTS and energy, where it is one node with the sparsest placement. Under LOMO the trees choose worse than the GP for runtime (91.7\%) but better for node hours (97.6\%). For the balanced objective the bracket gives the share of choices that exceed the runtime limit. Its efficiency is capped at 100\%, since a choice that exceeds the limit can use fewer node hours than the optimum. Among the rules that meet the limit in most decisions the GP has the highest capped efficiency, but the lookup violates the limit less often. Requiring a predicted probability of at least 0.8 of meeting the limit lowers the violations of the GP from 12 to 8\%. A constant band on the log scale gives the same choices, so this benefit comes from the log scale and not from the variation of $\sigma$.

The worst choices have an efficiency of about 45\%. They concern the smallest mesh on one node of Genoa. There the chosen configuration took 11 and 20~s in its timing and profiling runs and the measured optimum 5 and 11~s, while the iterations take about 3 to 4~s. A model cannot predict such start-up variation. The within-noise count accepts these choices because their noise level is very large. With every noise level capped at 10\% the GP still has 37, 30 and 31 choices within noise for runtime, energy and node hours, against 35 each for the lookup. The energy optimum coincides with the node hour optimum in 26 of the 40 decisions and with the runtime optimum in 14. Adding a fixed power of up to 500~W per node for memory, network and fans changes the energy optimum in at most 6 of the 40 decisions.

\begin{figure*}[!t]
\centering
\begin{subfigure}[t]{0.32\textwidth}
  \centering
  \includegraphics[width=\linewidth]{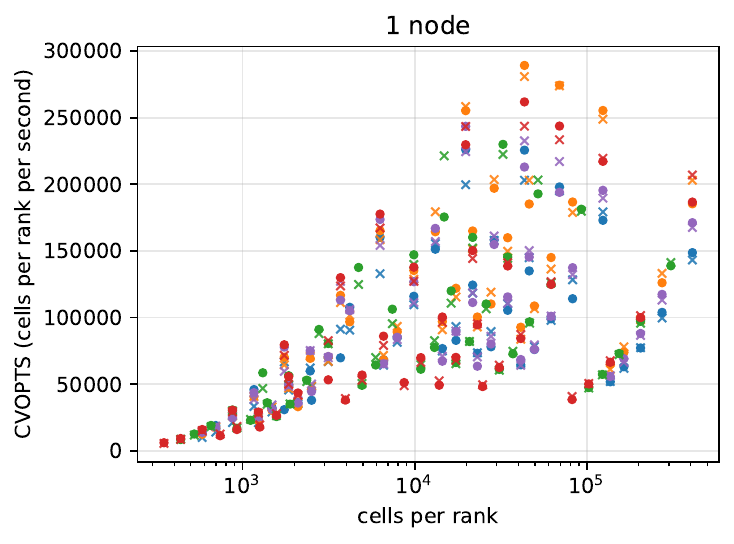}
  \caption{one node}
\end{subfigure}\hfill
\begin{subfigure}[t]{0.32\textwidth}
  \centering
  \includegraphics[width=\linewidth]{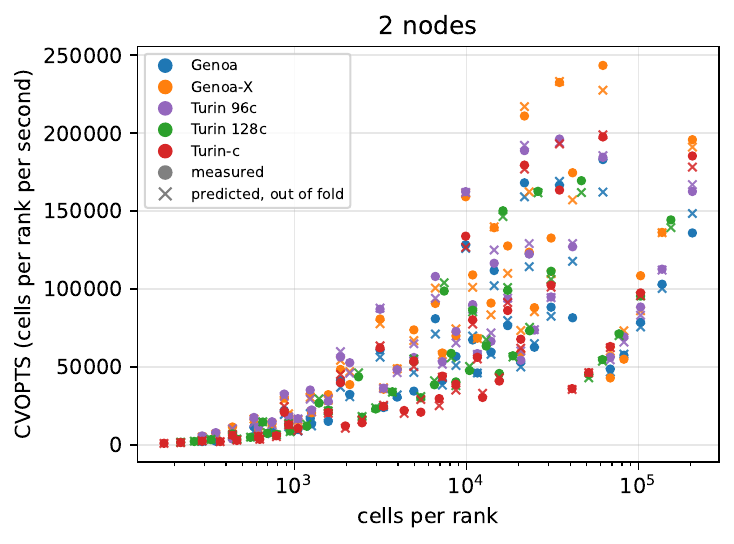}
  \caption{two nodes}
\end{subfigure}\hfill
\begin{subfigure}[t]{0.32\textwidth}
  \centering
  \includegraphics[width=\linewidth]{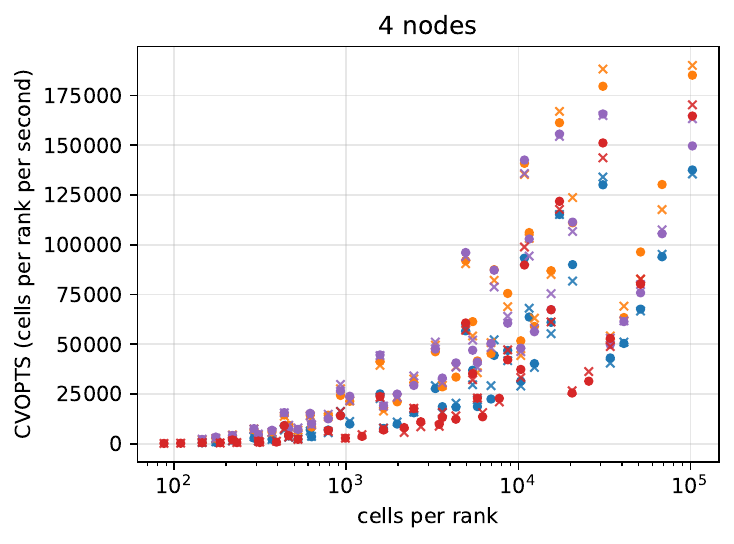}
  \caption{four nodes}
\end{subfigure}
\caption{Measured (dots) and predicted (crosses) CVOPTS by processor and node count}
\label{fig:cvopts-pred-meas}
\end{figure*}

Figure~\ref{fig:cvopts-pred-meas} shows the measured and predicted CVOPTS of every configuration. Per processor and node count, the configuration with the highest predicted CVOPTS is the measured optimum in 10 of the 14 groups and within 13\% of it in the others. The abstention rule of Section~\ref{sec:gen-abstention} flags an unmeasured processor but not an unmeasured mesh or placement of a measured processor, so such queries must be excluded by a range check.

\subsection{Sparsely Measured Processors}
\label{sec:sparse-grid}
Table~\ref{tab:sparse} reports the protocol in which only part of the grid of a processor has been measured. In this setting the models are needed. With a random quarter measured, the GP and the log target trees reach 95 to 96\% of the optimum for runtime, energy and node hours. The best measured configuration reaches 82 to 84\% and the lookup 84 to 94\%. The GP has the lowest prediction error, 6.9\% against 9.2\% for the log target trees, but the two choose equally well. Joint training across processors lowers the error. A separate GP per processor has a 1.9 times larger relative runtime RMSE and its intervals cover only 84\% of the unmeasured runs, against 93\% for the joint GP. It chooses about as well (97.0\% of the runtime optimum). As more of the grid is measured the advantage shrinks, because the measured runs increasingly contain the optimum.

\begin{table}[!t]
\caption{Sparsely measured processor, mean over five processors and ten seeds}
\label{tab:sparse}
\centering
\setlength{\tabcolsep}{2pt}
\resizebox{\columnwidth}{!}{%
\begin{tabular}{llrrrrr}
\toprule
 & & MdAPE & \multicolumn{4}{c}{Decision efficiency (\%)} \\
\cmidrule(lr){4-7}
$f$ & Model & runtime & CVOPTS & runtime & energy & node hours \\
\midrule
\multirow{9}{*}{0.25} & GP & \textbf{6.9} & 98.7 & \textbf{96.0} & 95.5 & 94.7 \\
 & XGB & 10.7 & 98.6 & 95.5 & \textbf{96.1} & 95.0 \\
 & XGB log & 9.2 & 98.8 & \textbf{96.0} & 95.2 & 95.6 \\
 & bandwidth rule & 17.9 & 97.2 & 94.4 & 94.2 & \textbf{96.1} \\
 & interpolation & 26.4 & 83.2 & 77.4 & 84.6 & 86.8 \\
 & lookup & 21.7 & 98.6 & 84.1 & 93.5 & 93.0 \\
 & best measured & --- & 65.0 & 82.4 & 82.8 & 84.1 \\
 & nearest proc. & --- & 86.8 & 83.8 & 90.2 & 93.7 \\
 & fixed rule, others & --- & \textbf{98.8} & 86.9 & 95.0 & 90.8 \\
\midrule
\multirow{3}{*}{0.5} & GP & \textbf{6.1} & 99.2 & 98.1 & 97.9 & 97.7 \\
 & XGB log & 7.1 & 99.2 & \textbf{98.5} & \textbf{98.0} & \textbf{98.2} \\
 & best measured & --- & 85.2 & 93.5 & 93.3 & 94.2 \\
\midrule
\multirow{3}{*}{0.75} & GP & \textbf{5.7} & \textbf{99.5} & \textbf{99.3} & \textbf{98.9} & \textbf{99.1} \\
 & XGB log & 6.4 & 99.3 & 99.0 & 98.8 & 98.7 \\
 & best measured & --- & 93.2 & 97.5 & 97.3 & 97.8 \\
\bottomrule
\end{tabular}}
\end{table}

A planned partial sweep is a more realistic alternative to a random one. Table~\ref{tab:cost} compares planned sweeps of the same size by the decompositions and node hours they need relative to the full sweep. It also gives the efficiency of the resulting choices. The column Other gives the best model-free choice among the best measured configuration, the lookup, the interpolation, the fixed rule and the fixed rule combined with the measured runs. Measuring every node count and placement on two interior meshes needs only 13\% of the node hours, because it avoids the largest mesh. With this sweep the lookup of the nearest measured mesh reaches 97.9\% of the runtime optimum and 98.0\% of the node hour optimum. The GP is not better, so the gain comes from the design of the sweep. A sweep of two placements over all meshes already contains most optima, so there too the measured runs suffice. The surrogate helps most when the measured runs are scattered over the grid, as in the random quarter.

\begin{table}[!t]
\caption{Cost and decision efficiency (\%) of partial sweeps with about a quarter of the runs}
\label{tab:cost}
\centering
\setlength{\tabcolsep}{2.5pt}
\resizebox{\columnwidth}{!}{%
\begin{tabular}{lcccccc}
\toprule
 & & & \multicolumn{2}{c}{Runtime} & \multicolumn{2}{c}{Node hours} \\
\cmidrule(lr){4-5}\cmidrule(lr){6-7}
Sweep & Decomp. & Node h & GP & Other & GP & Other \\
\midrule
full grid & 100 & 100 & --- & 100 & --- & 100 \\
random quarter & 32 & 25 & 96.0 & 87.6 & 94.7 & 93.0 \\
two interior meshes & 25 & 13 & 97.5 & 97.9 & 96.8 & 98.0 \\
two extreme meshes & 25 & 56 & 98.9 & 98.2 & 97.7 & 94.7 \\
two placements, all meshes & 37 & 28 & 98.0 & 99.3 & 97.4 & 98.7 \\
node sweep on four meshes & 31 & 16 & 98.0 & 98.8 & 97.7 & 98.0 \\
\bottomrule
\end{tabular}}
\end{table}

\section{Surrogate Model Accuracy}
\label{sec:surrogate-accuracy}

Table~\ref{tab:point-accuracy} compares the GP with tuned and untuned gradient boosted trees, random forests, trees on the log target and log-log interpolation along the measured curve of the same processor, node count and placement. Within the measured processors the GP has the lowest error on both targets, with a median error of 5.5\% for runtime and 0.41\% for power. On runtime its lead over the tuned trees is not significant under the corrected resampled $t$-test \cite{nadeau2003inference} ($p=0.30$, GP better in 32 of 50 folds). On power it is better in 49 of 50 folds ($p=0.04$). Trees on the log target come close on runtime but not on power. A separate GP for each processor reaches the same runtime median error but doubles the power error (30.1 against 16.3~W). Power depends mainly on node count, because the sockets run near their power ceiling. It is still not trivial: a table of the mean power per node of each processor and placement has an RMSE of 44.0~W and a rule that scales the TDP an RMSE of 144~W. The analytical model of \cite{law2025prediction}, fitted per processor, has no input for the placement and a median runtime error of 41\%.

The difference is largest when the mesh is new (LOMO in Table~\ref{tab:point-accuracy}). A tree is piecewise constant along the mesh axis and returns the level of a neighbouring mesh, while the GP follows the power law between meshes. Over all eight meshes its runtime median error is 6.5\%, against 18.4\% for the tuned trees. On the six interior meshes its RMSE is 4.3~s, against 5.1~s for the interpolation and 13.6~s for the tuned trees. The GP has a lower error than the interpolation on every processor, although not on every mesh.

\begin{table*}[!t]
\caption{Point prediction accuracy within the measured processors. LOMO: RMSE on the six interior meshes}
\label{tab:point-accuracy}
\centering
\begin{tabular}{lcccccc}
\toprule
 & \multicolumn{3}{c}{Runtime} & \multicolumn{3}{c}{Power} \\
\cmidrule(lr){2-4}\cmidrule(lr){5-7}
Model & RMSE (s) & MdAPE (\%) & LOMO (s) & RMSE (W) & MdAPE (\%) & LOMO (W) \\
\midrule
Gaussian process & $\mathbf{8.0 \pm 0.7}$ & \textbf{5.5} & \textbf{4.3} & $\mathbf{16.3 \pm 0.8}$ & \textbf{0.41} & \textbf{12.8} \\
XGBoost, tuned & $9.3 \pm 0.8$ & 6.6 & 13.6 & $22.6 \pm 3.4$ & 0.64 & 17.0 \\
XGBoost, untuned & $11.1 \pm 1.0$ & 6.8 & 13.7 & $24.7 \pm 1.6$ & 0.60 & 17.7 \\
XGBoost, log target & $8.2 \pm 1.0$ & 6.3 & 17.3 & $22.8 \pm 1.0$ & 0.67 & 16.6 \\
random forest & $8.9 \pm 1.2$ & 8.0 & 8.0 & $26.0 \pm 1.1$ & 0.63 & 18.0 \\
random forest, log target & $8.2 \pm 1.0$ & 7.6 & 18.5 & $23.8 \pm 0.9$ & 0.62 & 15.1 \\
interpolation & $36.5 \pm 3.3$ & 11.1 & 5.1 & $29.6 \pm 1.8$ & 0.61 & 14.2 \\
\bottomrule
\end{tabular}
\end{table*}

\section{Generalisation to Unseen Processors}
\label{sec:generalization}

\subsection{Error on a Withheld Processor}
\label{sec:gen-gap}
Table~\ref{tab:model-side} reports what happens when an entire processor is withheld. The power prediction transfers well, since it is set mainly by the node count and the number of ranks in use. The linear kernel term extrapolates along these quantities, so the error of the GP on a withheld processor is 5 to 12\% of the mean power, less than the trees on average. A log-linear rule on TDP and core share is as accurate (7.5\%). Runtime behaves differently. The error of the GP on a withheld processor is 28 to 80\%, 52\% on average, far above its in-distribution error. The trees on the log target do best (29\%) and are better than the GP on every processor. The \emph{bandwidth rule} uses only the specification sheet. It scales the runtime of the nearest measured processor at the same node count, mesh and share of cores by the ratio of socket memory bandwidth and reaches 41\%. For a processor that has never been measured, the GP adds nothing to this rule and the log target trees improve on it by about 12 points. This is consistent with a memory-bound code whose runtime follows the memory bandwidth.

The two model families fail in different ways. A tree is piecewise constant, so a withheld processor inherits the behaviour of the measured processor with the closest descriptors, a conservative guess. The GP extrapolates the trends it has fitted along L3 per core, bandwidth per core and memory transfer rate. With five processors these trends rest on very few distinct hardware points. Turin-c is the extreme case, because its 16-core CCX and 2~MB of L3 per core lie outside the range of every other processor. Withholding a whole generation is the stricter test. The errors then move in both directions: Genoa rises from 45 to 74\% while the 128-core Turin falls from 48 to 6\%. Trained and scored on the single node runs only, the GP lowers its mean error to 41\%, so part of the gap comes from the interconnect, which varies with the processor. Each variant moves the error between processors without removing it. The gap is therefore a matter of coverage of the architecture space that modelling choices alone are unlikely to remove.

\begin{table*}[!t]
\caption{Relative runtime RMSE (\%) on a withheld processor and mean relative power RMSE}
\label{tab:model-side}
\centering
\begin{tabular}{lrrrrrrr}
\toprule
 & \multicolumn{6}{c}{Runtime} & Power \\
\cmidrule(lr){2-7}
Model & Genoa & Genoa-X & Turin-96 & Turin-128 & Turin-c & mean & mean \\
\midrule
GP, Mat\'ern (runtime model) & 45.4 & 56.0 & 28.4 & 48.0 & 80.3 & 51.6 & 17.0 \\
GP, Mat\'ern + linear (power model) & 55.0 & 85.7 & 42.8 & 14.1 & 226.7 & 84.9 & 7.8 \\
GP on a log-linear mean & 41.2 & 59.3 & 43.1 & 26.1 & 120.2 & 58.0 & 9.5 \\
GP, nested kernel choice & 45.4 & 56.0 & 28.4 & 48.0 & 120.2 & 59.6 & 7.8 \\
GP, generation withheld & 73.9 & 48.9 & 34.1 & 6.1 & --- & --- & --- \\
GP, single node only & 29.8 & 36.6 & 23.7 & 15.7 & 98.5 & 40.8 & 9.3 \\
\midrule
XGBoost, tuned & 35.9 & 97.5 & 26.4 & 24.4 & 49.5 & 46.8 & 11.5 \\
XGBoost, untuned & 33.6 & 94.7 & 24.8 & 25.5 & 41.7 & 44.1 & 11.2 \\
random forest & 40.6 & 66.0 & 24.0 & 23.4 & 39.3 & 38.7 & 11.9 \\
XGBoost, log target & 34.2 & 38.9 & 23.8 & 17.8 & 31.7 & \textbf{29.3} & 10.5 \\
\midrule
bandwidth rule & 42.2 & 56.8 & 34.7 & 37.7 & 34.5 & 41.2 & --- \\
$2N \times$ TDP and core share, log-linear & --- & --- & --- & --- & --- & --- & \textbf{7.5} \\
\bottomrule
\end{tabular}
\end{table*}

The kernel and the feature set were chosen with knowledge of the withheld processors, so both choices were repeated by nested selection on the other four. The nested kernel choice keeps the adopted kernels except for the runtime of Turin-c, where it selects the log-linear mean and raises the error from 80 to 120\%. The reported runtime error on a withheld processor is therefore somewhat optimistic. A processor label lowers the in-distribution RMSE slightly (7.7 against 8.0~s) but makes an unseen processor unpredictable, with 121\% on average. The dimensionless ratios help on two processors and hurt on one, raising the mean from 52 to 58\%, so the adopted set uses the plain hardware descriptors.

\subsection{Out-of-Distribution Detection and Abstention}
\label{sec:gen-abstention}
The failure on a withheld processor can be detected before the prediction is used. Table~\ref{tab:abstention} gives both signals as multiples of their in-distribution median, with the share of runs above each threshold. In the standardised feature space every run of a withheld processor lies at least 3.7 times further from the training set than the median in-distribution run. With the threshold for each processor set from the other four only, the distance signal flags every run of four withheld processors without a false alarm. It misses Genoa, whose runs lie just below the threshold set by the others. The predictive $\sigma$ is a weaker signal. It measures distance in the metric of the kernel, where descriptors with long length scales count little, so at twice its median it flags only Turin-c. Within the measured processors neither signal ranks the errors (rank correlation below 0.06). The signal thus confirms from the data what the inventory of a resource manager already states, that the processor is new, which makes it a safeguard for automated use. Together with a range check on mesh size and placement it returns an abstention flag in place of a prediction.

\begin{table}[!t]
\caption{Abstention signals of the adopted surrogate}
\label{tab:abstention}
\centering
\setlength{\tabcolsep}{2.5pt}
\resizebox{\columnwidth}{!}{%
\begin{tabular}{lrrrrrr}
\toprule
Threshold & in-distr. & Genoa & Genoa-X & Turin-96 & Turin-128 & Turin-c \\
\midrule
distance, median & 1.0 & 3.7 & 6.5 & 5.0 & 4.8 & 12.1 \\
2$\times$ & 0.4\% & 100\% & 100\% & 100\% & 100\% & 100\% \\
3$\times$ & 0.0\% & 100\% & 100\% & 100\% & 100\% & 100\% \\
4$\times$ & 0.0\% & 0\% & 100\% & 100\% & 100\% & 100\% \\
8$\times$ & 0.0\% & 0\% & 0\% & 0\% & 0\% & 100\% \\
\midrule
$\sigma$, median & 1.0 & 1.5 & 1.0 & 0.9 & 1.6 & 15.2 \\
1.5$\times$ & 0.4\% & 28\% & 0\% & 0\% & 100\% & 100\% \\
3$\times$ & 0.0\% & 0\% & 0\% & 0\% & 0\% & 100\% \\
\bottomrule
\end{tabular}}
\end{table}

\subsection{Onboarding a New Processor with Few Runs}
\label{sec:gen-fewshot}
\begin{figure*}[!t]
\centering
\begin{subfigure}[t]{0.48\textwidth}
  \centering
  \includegraphics[width=\linewidth]{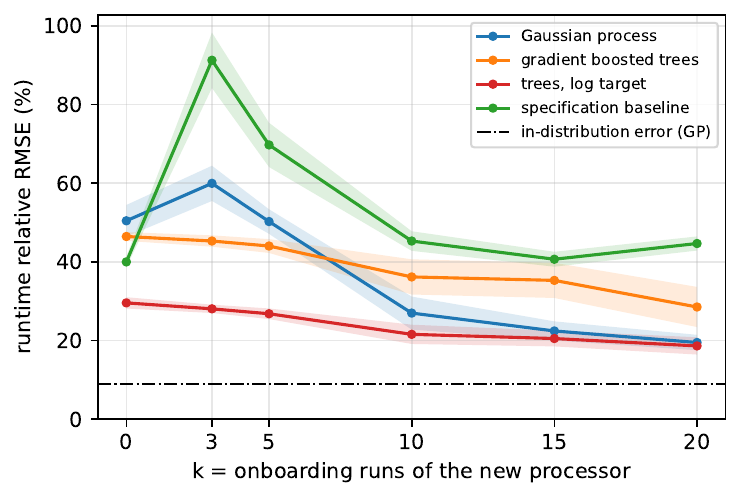}
  \caption{Runtime error on the new processor}
  \label{fig:fewshot-rt-err}
\end{subfigure}\hfill
\begin{subfigure}[t]{0.48\textwidth}
  \centering
  \includegraphics[width=\linewidth]{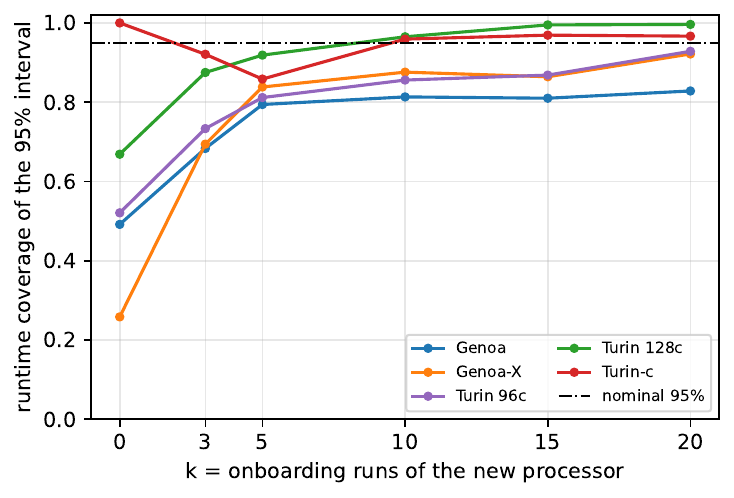}
  \caption{Coverage of the 95\% runtime interval}
  \label{fig:fewshot-rt-cov}
\end{subfigure}
\caption{Onboarding of a withheld processor with $k$ runs from the stratified sweep}
\label{fig:fewshot}
\end{figure*}

The surrogate does not reliably predict the runtime of a processor it has never measured. Two practical questions follow: how many runs of that processor are needed and which model to use while they are made. Figure~\ref{fig:fewshot} and Table~\ref{tab:fewshot} answer them with five test subsets of every processor and onboarding runs from the stratified sweep over five seeds. In the table, the bandwidth rule is corrected after each round by the median ratio of measured to predicted runtime over the onboarding runs. Best of $k$ is the best measured onboarding run of each mesh and Fixed rule the configuration that is best on average on the other four processors. At $k=0$ only the test subset of each processor is scored, so these values differ slightly from Table~\ref{tab:model-side}.

\begin{table*}[!t]
\caption{Onboarding with the stratified sweep, mean over processors, test subsets and seeds}
\label{tab:fewshot}
\centering
\begin{tabular}{llrrrrrr}
\toprule
 & & \multicolumn{6}{c}{onboarding runs $k$} \\
\cmidrule(lr){3-8}
Quantity & Model & 0 & 3 & 5 & 10 & 15 & 20 \\
\midrule
\multirow{4}{*}{runtime relative RMSE (\%)} & GP & $50.5 \pm 4.0$ & $60.0 \pm 4.5$ & $50.3 \pm 3.1$ & $27.0 \pm 4.2$ & $22.5 \pm 2.4$ & $19.5 \pm 2.0$ \\
 & XGB & $46.5 \pm 1.1$ & $45.3 \pm 1.4$ & $44.1 \pm 1.8$ & $36.2 \pm 4.5$ & $35.3 \pm 4.5$ & $28.6 \pm 5.1$ \\
 & XGB log & $29.6 \pm 1.4$ & $28.1 \pm 1.1$ & $26.8 \pm 1.3$ & $21.6 \pm 2.4$ & $20.5 \pm 2.0$ & $18.6 \pm 2.2$ \\
 & Bandw.\ rule & $40.0 \pm 1.3$ & $91.3 \pm 7.0$ & $69.8 \pm 5.6$ & $45.3 \pm 2.5$ & $40.7 \pm 1.9$ & $44.7 \pm 1.8$ \\
\midrule
\multirow{3}{*}{runtime MdAPE (\%)} & GP & 30.7 & 27.7 & 17.7 & 10.4 & 8.4 & 7.4 \\
 & XGB log & 20.3 & 16.9 & 15.1 & 12.5 & 10.8 & 9.5 \\
 & Switch & 20.3 & 18.4 & 14.8 & 9.9 & 8.7 & 7.5 \\
\midrule
\multirow{6}{*}{runtime decision (\%)} & GP & 91.4 & 87.9 & 89.6 & 93.7 & 95.0 & 95.2 \\
 & XGB & 91.7 & 93.5 & 93.2 & 94.4 & 94.2 & 94.1 \\
 & XGB log & 93.2 & 93.5 & 93.7 & 94.4 & 94.8 & 95.1 \\
 & Switch & 93.2 & 93.2 & 93.2 & 94.9 & 95.1 & 95.2 \\
 & Best of $k$ & --- & 60.3 & 61.6 & 64.9 & 70.9 & 77.5 \\
 & Fixed rule & 86.9 & 86.9 & 86.9 & 86.9 & 86.9 & 86.9 \\
\midrule
\multirow{4}{*}{energy decision (\%)} & GP & 94.1 & 92.4 & 92.8 & 92.7 & 93.7 & 94.5 \\
 & XGB log & 92.7 & 92.4 & 92.6 & 93.6 & 94.3 & 94.4 \\
 & Best of $k$ & --- & 61.9 & 60.6 & 64.9 & 73.6 & 75.9 \\
 & Fixed rule & 95.0 & 95.0 & 95.0 & 95.0 & 95.0 & 95.0 \\
\midrule
\multirow{3}{*}{power relative RMSE (\%)} & GP & 7.7 & 5.1 & 4.2 & 3.0 & 2.2 & 1.7 \\
 & XGB & 11.4 & 8.2 & 6.7 & 5.5 & 4.5 & 2.9 \\
 & XGB log & 10.4 & 6.9 & 6.4 & 5.7 & 5.2 & 3.8 \\
\bottomrule
\end{tabular}
\end{table*}

The ranking of the models changes as runs accumulate. Without any run of the new processor, the trees on the log target are the best model in error and in runtime choices. The GP at first gets worse as runs are added. Before onboarding it gives little weight to bandwidth per core. With the first runs this length scale roughly halves, so the model extrapolates along that feature before it has enough runs to do so reliably. From ten runs the GP has the lower median error (10.4 against 12.5\%) and from fifteen runs it makes runtime choices at least as good as the trees. Turin-c is the exception, where the GP reaches only 71\% of the runtime optimum after five runs. A switch that takes, after each round, the model with the lower leave-one-out error on the onboarding runs stays within half a point of the better model in runtime choices at every stage. It uses only the measured runs of the new processor, has no tuned parameter and is the recommended rule. From ten runs it selects the GP in most cases and adds its intervals. For power the GP is the best model from the first runs.

After twenty runs, one sixth of a full sweep, the runtime choices reach 95\% of the optimum. The best of the twenty measured runs reaches only 78\%, so the onboarding runs are useful only through the models. The remaining error is large on Genoa-X, whose relative runtime RMSE stays at 43\%, against 5 to 20\% on the other processors. For energy no model beats the fixed rule of the other processors, one node with the sparsest placement, within twenty runs. Taking the onboarding runs with the largest $\sigma$ in place of the stratified sweep lowers the error slightly but worsens the choices (94.4 against 95.2\% for runtime). Four variants of the GP did not speed up onboarding. A correction of the level of the new processor changes almost nothing, because the remaining error lies in the shape of the curves. A processor label slows adaptation and a multitask kernel in the spirit of \cite{swersky2013multitask} finds almost no additional correlation between the runs of one processor. A GP on the residual of the specification rule has a lower error up to five runs and intervals with nearly nominal coverage from the start, but it falls behind from ten runs.

\section{Uncertainty Quantification and Active Learning}
\label{sec:uncertainty-al}

Table~\ref{tab:calibration} compares the native interval of the GP with conformal alternatives over the ten splits. It gives the coverage at four nominal levels, the mean relative width of the 95\% interval, its Winkler score relative to the measured value, the CRPS of the log target and the coverage of the smallest mesh. At the nominal 95\% level the native interval covers 95.3\% of runtime and 95.0\% of power observations and scores better than every conformal interval. At other levels it is too wide in the centre and too narrow in the tails, as its nominal 50\% interval covers 64\% of runtime observations and its 99\% interval 97\%. This pattern is typical of heavy tailed residuals under a Gaussian noise model, so the interval is calibrated only near the 95\% level. The conformal intervals reach the level they are calibrated for but undercover in the centre. With 90 calibration runs per fold the finite-sample quantile makes them unbounded at 99\%. The Mondrian interval is unbounded already at 95\% for almost every run, because a mesh has only 4 to 22 calibration runs. Within the measured processors the predictive $\sigma$ barely varies and does not rank the errors (rank correlation $-0.03$), so the GP with one constant $\sigma$ scores almost the same. The value of the native interval lies in its log scale, which makes it relative, while its $\sigma$ matters mainly away from the data.

\begin{table*}[!t]
\caption{Prediction intervals within the measured processors, mean over the ten splits}
\label{tab:calibration}
\centering
\begin{tabular}{llcccccccc}
\toprule
Target & Interval & 50 & 80 & 95 & 99 & Width & Winkler & CRPS & Smallest \\
\midrule
\multirow{5}{*}{Runtime} & GP native & 63.5 & 87.9 & 95.3 & 97.2 & 45.1 & 66.0 & 5.78 & 87.0 \\
 & GP, constant $\sigma$ & 63.4 & 88.1 & 95.5 & 97.4 & 45.1 & 65.5 & 5.77 & 86.6 \\
 & log split conformal & 48.5 & 78.9 & 95.0 & $\infty$ & 48.0 & 69.3 & 5.90 & 83.7 \\
 & normalised conformal & 48.6 & 78.9 & 95.2 & $\infty$ & 47.9 & 69.5 & 5.91 & 84.6 \\
 & GP, noise per mesh & 61.6 & 87.0 & 95.7 & 97.5 & 45.7 & \textbf{65.4} & \textbf{5.74} & \textbf{96.7} \\
\midrule
\multirow{5}{*}{Power} & GP native & 68.1 & 88.5 & 95.0 & 96.8 & 3.83 & 7.00 & \textbf{0.51} & 86.9 \\
 & GP, constant $\sigma$ & 69.1 & 88.2 & 94.2 & 96.4 & 3.83 & 7.42 & 0.52 & 84.4 \\
 & log split conformal & 52.1 & 81.0 & 94.7 & $\infty$ & 4.52 & 7.91 & 0.55 & 83.9 \\
 & normalised conformal & 52.3 & 80.8 & 95.2 & $\infty$ & 4.38 & 7.42 & 0.54 & 86.9 \\
 & GP, noise per mesh & 68.3 & 88.1 & 95.3 & 97.4 & 4.15 & \textbf{6.70} & 0.52 & \textbf{94.0} \\
\bottomrule
\end{tabular}
\end{table*}

All methods with one noise level undercover the smallest mesh, whose elapsed time varies most between runs (Section~\ref{sec:runtime-def}). Replacing the single noise term by a noise variance per mesh removes this defect without changing the predictions. It raises the runtime coverage of the smallest mesh from 87 to 97\% and keeps every mesh between 93 and 97\% for both targets. Per processor the native interval covers 88 to 100\% of runtime and power observations. The spread of an ensemble of tree models that differ only in their random seed covers only 36\% of runtime and 42\% of power observations, so it is not a usable error bar. The coverage claims therefore hold on average over the measured processors. Per mesh they hold only with the noise level per mesh.

\subsection{Validity Under Architecture Shift}
\label{sec:uq-shift}
Under a change of processor none of the intervals holds its level. Before any run of the new processor exists, the coverage of the native runtime interval ranges from 26\% for Genoa-X to 100\% for Turin-c (Figure~\ref{fig:fewshot-rt-cov}). The interval widens away from the training data, which keeps the coverage of Turin-c, the most distant processor, at the nominal level, but not Genoa-X and the 96-core Turin, which the kernel regards as close to measured processors. For power the linear term makes the interval of a withheld processor so wide that it carries no information. Split conformal keeps the width of the training processors and covers only 78\% of runtime and 25\% of power observations. Onboarding runs bring the native coverage towards the nominal level, because the GP refits its noise level and length scales with every added run. After twenty runs it lies between 83 and 100\% per processor. Nominal coverage is still not guaranteed, so the abstention rule applies until about ten runs of a new processor exist.

\subsection{Active Learning}
\label{sec:al-results}
In a simulated acquisition experiment over ten seeds, ten runs are acquired in each of ten rounds from a pool of measured runs of the known processors. The alternate rule reaches the runtime accuracy of 100 random measurements with 20, greedy space filling \cite{wu2019greedy} with 30. The two rules that combine both values of $\sigma$ behave like the alternate rule. On a new processor, ranking the candidate runs by $\sigma$ gives no gain in the choices over the stratified sweep (Section~\ref{sec:gen-fewshot}). Applied to the full corpus, the acquisition rule selects as the most informative additions among 1872 candidate configurations the placement of two ranks per CCX, which the grid does not contain.

\section{Explainability}
\label{sec:chain-explainability}

\begin{figure*}[!t]
\centering
\begin{subfigure}[t]{0.5\textwidth}
  \centering
  \includegraphics[width=\linewidth]{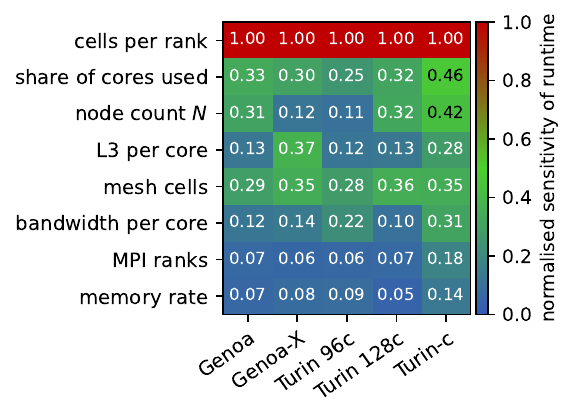}
  \caption{runtime}
\end{subfigure}%
\begin{subfigure}[t]{0.5\textwidth}
  \centering
  \includegraphics[width=\linewidth]{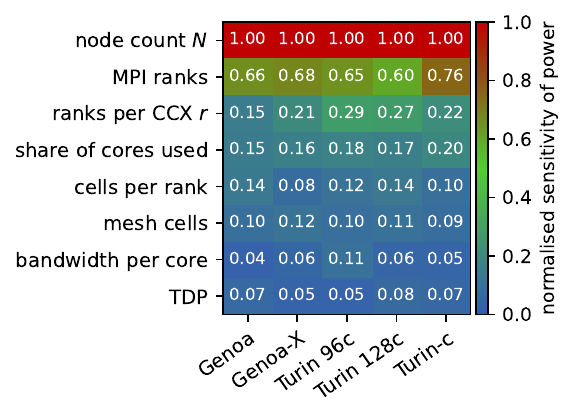}
  \caption{power}
\end{subfigure}
\caption{Permutation sensitivity of the surrogate per processor for the eight most influential features}
\label{fig:shap}
\end{figure*}

Figure~\ref{fig:shap} attributes the predictions to the inputs. In every test fold of the random split one feature is permuted across the fold. The increase in the error of the log target is then measured on the runs of each processor and normalised to the most influential feature. On every processor runtime is dominated by cells per rank, the load each rank carries. The share of cores in use, the mesh size and the node count follow. The mesh size has more weight for the elapsed time than for the CPU time used earlier, because the start-up time grows with the mesh that each run reads. The hardware enters through the memory hierarchy. L3 per core carries the largest hardware weight on Genoa-X (0.37), whose 3D V-Cache triples the capacity of the other parts. Bandwidth per core does so on the 96-core Turin and on Turin-c. Clocks, TDP and core count receive almost no weight, which agrees with the memory-bound behaviour of the code. The hardware descriptors take only five distinct values and several are collinear, so together they act as a smooth encoding of the processor. The attributions show how the model distributes its dependence on the processor, not a causal effect of any single descriptor. Permuting all hardware descriptors together attributes 13 to 26\% of the runtime sensitivity and 7 to 11\% of the power sensitivity to the hardware. Power is dominated by node count and rank count on every processor.

\section{Discussion}
\label{sec:discussion}

\subsection{Where the Surrogate Is Needed}
The results distinguish three situations. On a fully measured processor, for a new mesh the optimum of the nearest measured mesh is as good a choice as that of the surrogate. The surrogate still predicts every configuration with an interval, which a scheduler needs for runtime limits, energy budgets and backfilling, but it is not needed to choose the configuration. On a sparsely measured processor the models add more than ten points of runtime efficiency over the best measured run and the lookup, unless the partial sweep was planned to contain the likely optima. On a processor that was never measured the runtime prediction is unreliable. The distance signal flags most such queries and twenty stratified runs bring the choices to 95\% of the optimum. 

\subsection{Threats to Validity}
Only one CFD case is used, with eight meshes of one geometry, so the accuracy on other cases is not established. Each timed run covers 200 iterations, whose cost may differ from that of later iterations in a production run. The elapsed time includes the start-up of the run, whose share falls with the number of iterations. The optima of a production run with many more iterations may therefore lie at more nodes than those found here.

The corpus value is a single timing run. Its noise is estimated from the profiling run of the same configuration, so the noise level of a single configuration is itself uncertain. The within-noise criterion uses it only to separate real errors from near ties. The LOAO study rests on five processors, four of which share a generation with another measured processor. The errors for a single processor therefore understate the error on a genuinely new generation. Several modelling choices were made on the same corpus. The kernel and the feature set were checked by nested selection on the processors. The tuning of the reference trees saw the full corpus. The switch rule has no tuned parameter, while the noise estimator per mesh, the limit of the balanced objective and the onboarding variants were compared on the same splits, so their figures are somewhat optimistic. With five random restarts the runtime fit is unchanged. For power one restart finds other hardware length scales with almost the same predictions, so these length scales should not be interpreted.

Power is the package power reported by the processors, without the memory, network and other node components. Published measurements on DDR5 nodes report 10 to 13~W per NUMA domain of two channels for memory-bound codes \cite{afzal2023spechpc}, roughly 120 to 160~W for the 24 channels of a node here. This power could not be measured, because the running average power limit (RAPL) interface of AMD processors provides no DRAM domain \cite{schone2021zen2}. Adding a constant DRAM power of 25 to 250~W per node changes the measured energy optimum in at most 3 of the 40 decisions, at a cost of at most 2.7\% more energy. The energy choices of the surrogate then stay at 95.3 to 95.5\% of the optimum. Finally, the interconnect and the platform settings chosen by the provider vary together with the processor. Their effects are absorbed into the processor descriptors, so the surrogate describes these five configured systems, not the processor models in general. Before applying it to another cluster, a user should check that the power limit, memory speed and NPS mode match.

\subsection{Future Work}
The next step is a campaign that measures the placement of two ranks per CCX, selected by the acquisition rule. Further steps are a test of the onboarding procedure on a genuinely new processor, longer runs that separate the start-up from the iterations and an extension to the UAP-FOAM solver \cite{law2025prediction}.

\section{Conclusion}
\label{sec:conclusion}

A Gaussian process on logarithmic features predicts the elapsed runtime of OpenFOAM on five Zen~4 and Zen~5 EPYC systems as configured by the provider, with a median error of 5.5\% and the socket power with 0.4\%. It is more accurate than tuned gradient boosted trees on power and for unmeasured mesh sizes. Its relative 95\% interval covers 95\% of the observations on average. With a noise level per mesh it covers 93 to 97\% on every mesh.

Judged against the measured noise of the elapsed time, its choices of node count and placement are as good as the optimum in 32 to 38 of 40 decisions. On a fully measured processor the optimum of the nearest measured mesh is as good. A planned partial sweep of two interior meshes, at 13\% of the node hours of a full sweep, then suffices for lookup choices within about 2\% of the optimum. The surrogate is needed where measurements are missing. With a random quarter of a processor measured it reaches 95\% of the optimum against 82 to 84\% for the best measured run. A distance signal flags four of the five processors when they are withheld, with a threshold set on the others. After twenty runs of a new processor, the choices reach 95\% of the runtime optimum, against 78\% for the best of these runs.

\section*{Acknowledgements}

This work was supported by the European High Performance Computing Joint Undertaking and Poland, Germany, Spain, Hungary, France and Greece [grant agreement number 101093457]. This publication expresses the opinions of the authors and not necessarily those of the EuroHPC JU and Associated Countries which are not responsible for any use of the information contained in this publication. The authors thank the AMD company for granting access to the HPC platforms.

\bibliographystyle{elsarticle-num}
\bibliography{references}

\end{document}